\documentclass[11pt,a4paper]{article}
\usepackage[T1]{fontenc}
\usepackage{lmodern}
\usepackage{amsmath,amssymb,amsthm,bm}
\usepackage[margin=25mm]{geometry}
\usepackage{xcolor}
\usepackage[hidelinks]{hyperref}
\usepackage{microtype}
\newcommand{\dd}{\mathrm{d}}
\newcommand{\Str}{\operatorname{STr}}
\newcommand{\Tr}{\operatorname{Tr}}
\newcommand{\Ad}{\operatorname{Ad}}

\newcommand{\cA}{\mathcal{A}}
\newcommand{\cF}{\mathcal{F}}
\newcommand{\GN}{G_{\mathrm N}}
\newcommand{\labterm}[2]{\underbrace{#1}_{\text{\strut #2}}}
\title{Semi-Cartan Supergeometry for Four-Dimensional Supergravity}
\author{Chen-Hsu Chien\\[3pt]\small Department of Mathematics and Statistics, Masaryk University\\\small\href{mailto:chien@math.muni.cz}{\texttt{chien@math.muni.cz}}}
\date{}
\begin{document}
\maketitle

\begin{abstract}
A restricted class of reductive Cartan supergeometries in which the isotropy subgroup coincides with the underlying even subgroup is considered and termed semi-Cartan supergeometry. For $\mathbf G=\mathrm{OSp}(\mathcal N\vert4)$ with even isotropy $\mathbf H=\mathrm{Sp}(4,\mathbb R)\times\mathrm O(\mathcal N)$, the exceptional isomorphism $\mathfrak{sp}(4,\mathbb R)\cong\mathfrak{so}(2,3)$ permits an explicit spinor-matrix description with a purely odd base modeled on $\mathbf G/\mathbf H$. The fermionic soldering form $\boldsymbol\Psi$ then contributes quadratically to the even part of the Cartan curvature, while the Cartan torsion is given by its covariant derivative. After supplying a four-dimensional spacetime realization and a Lorentz reduction, a fixed-insertion curvature pairing yields the MacDowell--Mansouri gravitational and gravitino action. Its component terms are derived directly from matrix contractions, and the additional sectors required for $\mathcal N=2,4$ supergravity are identified. The construction recovers minimal $\mathcal N=1$ AdS supergravity and clarifies the geometric requirements for possible higher-dimensional extensions.
\end{abstract}

\section{Introduction}

Cartan supergeometry organizes the vielbein, spin connection, and fermionic fields through a Lie superalgebra and a choice of isotropy subgroup \cite{Eder}. Its curvature provides a natural setting for the MacDowell--Mansouri formulation, in which a symmetry-breaking insertion converts a quadratic curvature expression into a gravitational action \cite{MM,Castellani}. The choice of isotropy and the choice of curvature pairing play distinct roles: the former determines the soldering directions, while the latter determines the dynamics.

The present work considers the special choice $\mathbf H=\mathbf G_0$, for which the homogeneous superspace is purely odd; the resulting structure is termed \emph{semi-Cartan supergeometry}. For $\mathbf G=\mathrm{OSp}(\mathcal N\vert4)$, the matrix representation of the semi-Cartan superconnection separates the even connection from the fermionic soldering form. A four-dimensional spacetime realization must be supplied separately. The isomorphism $\mathfrak{sp}(4,\mathbb R)\cong\mathfrak{so}(2,3)$ then identifies the spinor block with Lorentz and AdS translational components, while Clifford traces determine their contractions in the action.

A complete matrix-index derivation of this action is given, including its internal-curvature, quartic-fermion, and boundary terms. The $\mathcal N=1$ case yields minimal AdS supergravity; the $\mathcal N=2,4$ cases identify a geometric sector requiring a locally supersymmetric completion. Spinor conventions and the curvature reduction are collected in the appendices. A brief outlook explains which features rely on the low-dimensional isomorphism and which can survive in higher-dimensional matrix formulations.

\section{Semi-Cartan supergeometry}

All geometric objects are defined in the smooth supermanifold category: the base $\mathbf{\mathcal M}$ and total space $\mathbf{\mathcal P}$ are supermanifolds, the structure group $\mathbf H\subset\mathbf G$ is a closed Lie subsupergroup, and $\mathfrak h\subset\mathfrak g$ is the corresponding inclusion of Lie superalgebras. We use their functors of points on finite-dimensional real Grassmann algebras $\Lambda=\Lambda_0\oplus\Lambda_1$; all maps and differential forms are natural in $\Lambda$ and supersmooth \cite{Eder}.

For $\mathfrak g=\mathfrak g_0\oplus\mathfrak g_1$, write $\mathfrak g(\Lambda):=\mathfrak g\otimes_{\mathbb R}\Lambda$. The total parity $|X\otimes\lambda|=|X|+|\lambda|\pmod 2$ gives the even Grassmann envelope
\begin{equation}
 \mathfrak g(\Lambda)_0=(\mathfrak g_0\otimes\Lambda_0)\oplus(\mathfrak g_1\otimes\Lambda_1).
\end{equation}
All tensor products are over $\mathbb R$, and the bracket on $\mathfrak g(\Lambda)$ is the graded scalar extension of that on $\mathfrak g$. Thus an even generator carries an even Grassmann coefficient and an odd generator carries an odd coefficient; both contributions are total-even. Explicitly, for bases $\{T_A\}$ of $\mathfrak g_0$ and $\{Q_r\}$ of $\mathfrak g_1$,
\begin{equation}
 X=\sum_A T_A\otimes a^A+\sum_r Q_r\otimes\psi^r,
 \qquad a^A\in\Lambda_0,\qquad\psi^r\in\Lambda_1.
\end{equation}

In the semi-Cartan case, the structure supergroup $\mathbf H$ is the ordinary even group $H=G_0$ regarded as a purely even Lie supergroup, so $\mathfrak h=\mathfrak g_0$. Although $\mathbf H$ has no odd coordinates, its $\Lambda$-points admit even nilpotent parameters, with $\operatorname{Lie}(\mathbf H(\Lambda))=\mathfrak g_0\otimes_{\mathbb R}\Lambda_0$. The principal bundle is therefore understood in the supermanifold category, with purely even fibres and a purely odd base. The canonical reductive decomposition satisfies
\begin{equation}
 [\mathfrak g_0,\mathfrak g_0]\subseteq\mathfrak g_0,
 \qquad [\mathfrak g_0,\mathfrak g_1]\subseteq\mathfrak g_1,
 \qquad [\mathfrak g_1,\mathfrak g_1]\subseteq\mathfrak g_0.
\end{equation}
Consequently, $\mathbf G/\mathbf H$ is purely odd, of superdimension $(0\vert\dim\mathfrak g_1)$.

A \emph{semi-Cartan supergeometry} consists of a principal $\mathbf H$-superbundle $\pi:\mathbf{\mathcal P}\to\mathbf{\mathcal M}$ over a base of this superdimension, together with a supersmooth natural family of $\Lambda_0$-linear connection forms
\begin{equation}
 \cA_\Lambda\in\Omega^1\!\left(\mathbf{\mathcal P}(\Lambda),\mathfrak g(\Lambda)_0\right).
\end{equation}
For each $\Lambda$, the evaluated bundle is principal with structure group $\mathbf H(\Lambda)$, and the connection satisfies vertical reproduction, equivariance, and absolute parallelism:
\begin{equation}\label{eq:axioms}
 \cA_\Lambda(X^*)=X \; (X\in\mathfrak g_0\otimes\Lambda_0),
 \quad R_h^*\cA_\Lambda=\Ad(h^{-1})\cA_\Lambda \; (h\in\mathbf H(\Lambda)),\quad
 \cA_{\Lambda,u}:T_u\mathbf{\mathcal P}(\Lambda)\xrightarrow{\sim}\mathfrak g(\Lambda)_0.
\end{equation}
The last map is $\Lambda_0$-linear; its modules need not be free. Intrinsically, this family is an even $\mathfrak g$-valued super one-form giving an isomorphism $T\mathbf{\mathcal P}\cong\mathbf{\mathcal P}\times\mathfrak g$. Thus the semi-Cartan definition retains all Cartan axioms while restricting the isotropy to the classical even group. The adjective ``even'' refers to superparity, independently of exterior degree.

Suppressing the evaluation subscript, the connection and curvature decompose canonically as
\begin{equation}\label{eq:split}
    \cA=\mathbf A+\boldsymbol\Psi,\qquad\cF=\dd\cA+\tfrac12[\cA\wedge\cA]=\cF_0+\cF_1,
\end{equation}
where
\begin{equation}
    \cF_0=F_{\mathbf A}+\tfrac12[\boldsymbol\Psi\wedge\boldsymbol\Psi]=\dd\mathbf A+\tfrac12[\mathbf A\wedge\mathbf A]+\tfrac12[\boldsymbol\Psi\wedge\boldsymbol\Psi],\qquad
 \cF_1=D_{\mathbf A}\boldsymbol\Psi=\dd\boldsymbol\Psi+[\mathbf A\wedge\boldsymbol\Psi].
\end{equation}
At each $\Lambda$, $\mathbf A_\Lambda$ takes values in $\mathfrak g_0\otimes\Lambda_0$ and is a principal $\mathbf H(\Lambda)$-connection, while $\boldsymbol\Psi_\Lambda$ takes values in $\mathfrak g_1\otimes\Lambda_1$ and is horizontal and equivariant. Absolute parallelism identifies the latter with the odd soldering form:
\begin{equation}
 T\mathbf{\mathcal M}\cong\mathbf{\mathcal P}\times_{\mathbf H}\mathfrak g_1.
\end{equation}
The parity of its coordinate coefficients depends on the tangent directions. On the purely odd base, a local section and odd coordinates $\theta^\alpha$ give
\begin{equation}
 \boldsymbol\Psi=\sum_{r,\alpha}Q_r\,E^r{}_{\alpha}(\theta)\,\dd\theta^\alpha,
 \qquad |E^r{}_{\alpha}|=0.
\end{equation}
Since $\dd\theta^\alpha$ has intrinsic parity one, this form is total-even. An evaluated even tangent vector has odd Grassmann components along these directions, so contraction yields values in $\mathfrak g_1\otimes\Lambda_1$. On ordinary spacetime, the differentials $\dd x^\mu$ instead have intrinsic parity zero, and the gravitino coefficients themselves belong to $\Lambda_1$, as explained below.

The subscripts on $\cF$ denote the Lie-superalgebra grading. Since $\mathfrak g/\mathfrak h\cong\mathfrak g_1$, the intrinsic Cartan torsion is $\cF_1$, while $\cF_0$ contains the quadratic contribution of the odd soldering form to the even curvature. The optional condition
\begin{equation}\label{eq:evenconstraint}
 \cF_0=0\quad\Longleftrightarrow\quad
 F_{\mathbf A}=-\tfrac12[\boldsymbol\Psi\wedge\boldsymbol\Psi]
\end{equation}
constrains the even curvature and does not generally determine $\mathbf A$ uniquely. It is not imposed below.

\section{The orthosymplectic model and its spacetime realization}

For the orthosymplectic model, the classical even group $H=\mathrm{Sp}(4,\mathbb R)\times\mathrm O(\mathcal N)$ is understood as the purely even structure supergroup $\mathbf H$. Consider the real form
\begin{equation}
 \mathbf G=\mathrm{OSp}(\mathcal N\vert4),\qquad
 \mathbf H=\mathrm{Sp}(4,\mathbb R)\times\mathrm O(\mathcal N),\qquad
 \mathfrak g_1\cong\mathbb R^{\mathcal N}\otimes\Delta,
\end{equation}
where $\Delta$ is the real four-dimensional symplectic spinor representation and $\mathfrak{sp}(4,\mathbb R)\cong\mathfrak{so}(2,3)$. Its semi-Cartan base has dimension $(0\vert4\mathcal N)$. Local forms are obtained by pulling back $(\cA,\cF)$ along a section $s:\mathbf U\to\mathbf{\mathcal P}$, with $\mathbf U\subset\mathbf{\mathcal M}$; the notation $s^*$ is suppressed. The symplectic block is displayed first, using spinor indices $\alpha,\beta=1,\ldots,4$ and internal indices $i,j=1,\ldots,\mathcal N$. A combined matrix index $\mathsf I$ therefore ranges over $(\alpha,i)$. A local Cartan connection is
\begin{equation}\label{eq:blockA}
 \cA^{\mathsf I}{}_{\mathsf J}
 =\begin{pmatrix}
 A^\alpha{}_{\beta}&\ell^{-1/2}\Psi^\alpha{}_{j}\\
 -\ell^{-1/2}\bar\Psi^i{}_{\beta}&B^i{}_{j}
 \end{pmatrix},\qquad
 \bar\Psi^i{}_{\beta}=\delta^{ij}\Psi^\alpha{}_{j}C_{\alpha\beta}.
\end{equation}
Here $\ell>0$ is a length scale, identified below with the AdS radius. The blocks act as $A:\Delta\to\Delta$, $B:\mathbb R^{\mathcal N}\to\mathbb R^{\mathcal N}$, and $\Psi:\mathbb R^{\mathcal N}\to\Delta$, with one-form coefficients. Internal indices are raised and lowered using $\delta_{ij}$. The orthosymplectic condition gives
\begin{equation}
 A_{\alpha\beta}:=C_{\alpha\gamma}A^\gamma{}_{\beta}=A_{\beta\alpha},
 \qquad B_{ij}:=\delta_{ik}B^k{}_{j}=-B_{ji}.
\end{equation}
The diagonal blocks represent the $\mathfrak{sp}(4,\mathbb R)$ and $\mathfrak{so}(\mathcal N)$ components. The rectangular block $\Psi$ encodes the odd component $\boldsymbol\Psi$, with its lower-left block fixed by Majorana conjugation. Appendix~\ref{app:spin} fixes the supertranspose and reality conventions.

The purely odd base supplies no four-dimensional integration domain. An oriented spin four-manifold $M$ carrying independently specified Grassmann-valued one-forms of the block structure \eqref{eq:blockA} is therefore introduced. These fields are additional geometric data, not a pullback of the purely odd geometry. For a fixed test algebra $\Lambda$, their local coefficient functions are smooth and Grassmann-valued. On a spacetime coordinate patch, they have the expressions
\begin{equation}
 A^\alpha{}_{\beta}=A_\mu{}^\alpha{}_{\beta}\,\dd x^\mu,
 \qquad \Psi^\alpha{}_{j}=\Psi_\mu{}^\alpha{}_{j}\,\dd x^\mu,
 \qquad B^i{}_{j}=B_\mu{}^i{}_{j}\,\dd x^\mu.
\end{equation}
Here $\mu$ labels a spacetime covector, while $\alpha,\beta,i,j$ retain their matrix meanings. In a local trivialization, the coefficient fields satisfy
\begin{equation}
 A_\mu(x)\in\mathfrak{sp}(4,\mathbb R)\otimes\Lambda_0,
 \qquad B_\mu(x)\in\mathfrak{so}(\mathcal N)\otimes\Lambda_0,\qquad
 \Psi_\mu(x)\in\operatorname{Hom}(\mathbb R^{\mathcal N},\Delta)\otimes\Lambda_1.
\end{equation}
Consequently, the diagonal and full off-diagonal components belong to
\begin{equation}
 \mathbf A=\operatorname{diag}(A,B)
 \in\Omega^1(M)\otimes_{\mathbb R}(\mathfrak g_0\otimes\Lambda_0),\qquad
 \boldsymbol\Psi=\ell^{-1/2}\begin{pmatrix}0&\Psi\\-\bar\Psi&0\end{pmatrix}
 \in\Omega^1(M)\otimes_{\mathbb R}(\mathfrak g_1\otimes\Lambda_1).
\end{equation}
These memberships are understood locally; globally the fields have the corresponding bundle transformation laws. The Grassmann parity is carried by the coefficients, whereas $\dd x^\mu$ has coefficient parity zero and exterior degree one. For example, if $\Lambda=\bigwedge(\xi^1,\xi^2)$, real representation bases give
\begin{equation}
 A_\mu{}^\alpha{}_{\beta}(x)
 =a_\mu{}^\alpha{}_{\beta}(x)+a_{\mu,12}{}^\alpha{}_{\beta}(x)\,\xi^1\xi^2,\qquad
 \Psi_\mu{}^\alpha{}_{j}(x)
 =\psi_{\mu,1}{}^\alpha{}_{j}(x)\,\xi^1+\psi_{\mu,2}{}^\alpha{}_{j}(x)\,\xi^2.
\end{equation}
The coefficients on the right are ordinary smooth functions, and $B_\mu{}^i{}_j$ has an even expansion analogous to $A_\mu{}^\alpha{}_{\beta}$. The generators $\xi^1,\xi^2$ are external Grassmann parameters, not spacetime coordinates. In the complex Weyl basis of Appendix~\ref{app:spin}, the matrix entries instead belong to $\Lambda\otimes_{\mathbb R}\mathbb C$, subject to the stated reality conditions.

This additional spacetime realization retains the block structure and curvature formula; it does not impose the semi-Cartan absolute-parallelism axiom on $M$. Incorporating even and odd soldering directions into a single Cartan superspace instead requires Lorentz--internal isotropy and a base of dimension $(4\vert4\mathcal N)$.

A Lorentz reduction of the symplectic sector is now performed. The ten matrices $\gamma_{ab}=\frac12[\gamma_a,\gamma_b]$ and $\gamma_a$ span $\mathfrak{sp}(4,\mathbb R)$ in the spin representation. Consequently, the one-form $A^\alpha{}_{\beta}$ has the unique expansion
\begin{equation}\label{eq:Aspin}
 A^\alpha{}_{\beta}
 =\frac14\omega^{ab}(\gamma_{ab})^\alpha{}_{\beta}
  +\frac1{2\ell}e^a(\gamma_a)^\alpha{}_{\beta},
 \qquad a,b=0,\ldots,3,
\end{equation}
whose coefficients can be recovered directly from the matrix entries:
\begin{equation}\label{eq:projections}
 \omega^{ab}=-\frac12(\gamma^{ab})^\beta{}_{\alpha}A^\alpha{}_{\beta},
 \qquad e^a=\frac\ell2(\gamma^a)^\beta{}_{\alpha}A^\alpha{}_{\beta}.
\end{equation}
The Lorentz indices $a,b$ label Clifford basis elements. The extracted $e^a$ is required to be an invertible Grassmann-valued coframe, equivalently one whose body is nondegenerate, with conventions $\eta=\operatorname{diag}(-,+,+,+)$, $\varepsilon_{0123}=1$, and $R^{ab}=\dd\omega^{ab}+\omega^a{}_c\wedge\omega^{cb}$. Suppressing only the spinor matrix indices, \eqref{eq:Aspin} becomes $A=\omega+\ell^{-1}e$, with $\omega=\frac14\omega^{ab}\gamma_{ab}$ and $e=\frac12e^a\gamma_a$.

The curvature of the Grassmann-valued spacetime connection follows from the same matrix-index rule
\begin{equation}
 \cF^{\mathsf I}{}_{\mathsf J}
 =\dd\cA^{\mathsf I}{}_{\mathsf J}
  +\cA^{\mathsf I}{}_{\mathsf K}\wedge\cA^{\mathsf K}{}_{\mathsf J}.
\end{equation}
Summing the intermediate index over the spinor and internal blocks gives
\begin{equation}\label{eq:blockF}
 \cF^{\mathsf I}{}_{\mathsf J}
 =\begin{pmatrix}
 (F_A)^\alpha{}_{\beta}-\ell^{-1}\Psi^\alpha{}_{k}\wedge\bar\Psi^k{}_{\beta}
 &\ell^{-1/2}\rho^\alpha{}_{j}\\
 -\ell^{-1/2}\bar\rho^i{}_{\beta}
 &(F_B)^i{}_{j}-\ell^{-1}\bar\Psi^i{}_{\alpha}\wedge\Psi^\alpha{}_{j}
 \end{pmatrix},
\end{equation}
where every contraction is ordinary matrix multiplication with the exterior product:
\begin{align}\label{eq:indexcurvatures}
 (F_A)&^\alpha{}_{\beta}
 =\dd A^\alpha{}_{\beta}+A^\alpha{}_{\gamma}\wedge A^\gamma{}_{\beta},
  &(F_B)&^i{}_{j}=\dd B^i{}_{j}+B^i{}_{k}\wedge B^k{}_{j},\\
 \rho^\alpha{}_{j}
 &=\dd\Psi^\alpha{}_{j}+A^\alpha{}_{\beta}\wedge\Psi^\beta{}_{j}
   +\Psi^\alpha{}_{k}\wedge B^k{}_{j},\quad
 &\bar\rho^i{}_{\beta}
 &=\dd\bar\Psi^i{}_{\beta}+\bar\Psi^i{}_{\alpha}\wedge A^\alpha{}_{\beta}
   +B^i{}_{j}\wedge\bar\Psi^j{}_{\beta}.\nonumber
\end{align}
Henceforth, $\Psi=(\Psi_1\ \cdots\ \Psi_{\mathcal N})$ is written with $(\Psi_j)^\alpha=\Psi^\alpha{}_{j}$, along with $\Psi^i=\delta^{ij}\Psi_j$ and $\bar\Psi_i=\delta_{ij}\bar\Psi^j$. A spinor bilinear is simply the matrix contraction
\begin{equation}\label{eq:bilinearcontraction}
 \bar\Psi_i\wedge\mathsf Q\Psi^j
 :=\bar\Psi_{i\alpha}\wedge\mathsf Q^\alpha{}_{\beta}\Psi^{\beta j},
\end{equation}
for a spinor matrix $\mathsf Q$. With this convention, \eqref{eq:blockF} is equivalently
\begin{equation}
 \cF=\begin{pmatrix}
 F_A-\ell^{-1}\Psi\wedge\bar\Psi&\ell^{-1/2}\rho\\
 -\ell^{-1/2}\bar\rho&F_B-\ell^{-1}\bar\Psi\wedge\Psi
 \end{pmatrix}.
\end{equation}
The internal connection in $\rho=\dd\Psi+A\wedge\Psi+\Psi\wedge B$ acts from the right because $j$ is a column index. Raising this index and using $B_{ij}=-B_{ji}$ gives the usual vector notation
\begin{equation}\label{eq:spinorderivative}
 (D\Psi^i)^\alpha=\dd\Psi^{\alpha i}
 +\frac14\omega^{ab}(\gamma_{ab})^\alpha{}_{\beta}\wedge\Psi^{\beta i}
 +B^i{}_{j}\wedge\Psi^{\alpha j},
 \qquad \rho^i=D\Psi^i+\ell^{-1}e\wedge\Psi^i.
\end{equation}

Finally, applying the same Clifford decomposition to the upper-left curvature block via the Fierz identity in Appendix~\ref{app:spin} gives
{\small
\begin{equation}\label{eq:curvatures}
\begin{gathered}
(\cF_{11})^\alpha{}_{\beta}
 =\frac14\mathcal R^{ab}(\gamma_{ab})^\alpha{}_{\beta}
   +\frac1{2\ell}\mathcal T^a(\gamma_a)^\alpha{}_{\beta},\\
 \mathcal R^{ab}
 =R^{ab}+\ell^{-2}e^a\wedge e^b
   +\frac1{2\ell}\bar\Psi_i\wedge\gamma^{ab}\Psi^i,\quad
 \mathcal T^a
 =\dd e^a+\omega^a{}_b\wedge e^b
   -\frac12\bar\Psi_i\wedge\gamma^a\Psi^i,\quad
 \widehat F_B=F_B-\ell^{-1}\bar\Psi\wedge\Psi.
\end{gathered}    
\end{equation}
}
The projections $-\frac12\Tr(\gamma^{ab}\cF_{11})$ and $\frac\ell2\Tr(\gamma^a\cF_{11})$ recover $\mathcal R^{ab}$ and $\mathcal T^a$. Thus the even component $\cF_0$ contains $\mathcal R^{ab}$, $\mathcal T^a$, and $\widehat F_B$, whereas $\rho^i$ belongs to the odd component $\cF_1$. The spacetime torsion $\mathcal T^a$ is distinct from the intrinsic semi-Cartan torsion, which is quotient-valued and odd.

\section{The Geometric Supergravity Action}

The invariant pairing gives a Chern--Weil form satisfying
\begin{equation}
 \delta\Str(\cF\wedge\cF)=2\dd\Str(\delta\cA\wedge\cF).
\end{equation}
Its integral therefore has no bulk field equations for compactly supported variations on a fixed bundle. The MacDowell--Mansouri construction replaces this pairing by one invariant under the Lorentz--internal subgroup \cite{MM,Castellani}. Define
\begin{equation}\label{eq:insertions}
 J=\gamma_0\gamma_1\gamma_2\gamma_3=i\gamma_5,
 \qquad \mathbf\Gamma=\operatorname{diag}(J,0_{\mathcal N}),
 \qquad \mathbf P=\operatorname{diag}(\mathbb I_4,2\mathbb I_{\mathcal N}).
\end{equation}
Here $J^2=-1$ and $J$ acts on spinors. The convention $\Str X=\Tr X_{11}-\Tr X_{22}$, the negative of the defining $\mathcal N\vert4$ supertrace, is adopted here and absorbed into the action normalization.\footnote{The Holst--MacDowell--Mansouri deformation and its chiral limit are discussed in \cite{Eder,EderSahlmann}. Here the undeformed, parity-even MacDowell--Mansouri insertion is used.}

The supertrace contracts the remaining matrix indices. Since the internal block of $\mathbf\Gamma$ vanishes, the contraction is
\begin{equation}\label{eq:indextrace}
 \Str(\cF\wedge\mathbf P\cF\mathbf\Gamma)
 =\left[(\cF_{11})^\alpha{}_{\beta}\wedge(\cF_{11})^\beta{}_{\gamma}
-\frac2\ell\rho^\alpha{}_{i}\wedge\bar\rho^i{}_{\gamma}\right] J^\gamma{}_{\alpha}.
\end{equation}
Thus the Lorentz contractions in the action follow from the Clifford traces, while the internal sum follows from the off-diagonal matrix product. Using Appendix~\ref{app:spin} gives the exact geometric functional
\begin{align}\label{eq:SMM}
 S_{\mathrm{geom}}
 &=-\frac{\ell^2}{16\pi\GN}\int_M
 \Str(\cF\wedge\mathbf P\cF\mathbf\Gamma)\nonumber\\
 &=\frac1{16\pi\GN}\int_M
 \left[\frac{\ell^2}{4}\varepsilon_{abcd}\mathcal R^{ab}\wedge\mathcal R^{cd}-2\ell\,\bar\rho_i\wedge J\rho^i\right].
\end{align}
Here $\GN$ is Newton's constant. No quadratic term in $\mathcal T^a$ remains: the corresponding Clifford traces vanish identically. The fixed insertions preserve local Lorentz and internal orthogonal transformations, but not the full orthosymplectic gauge symmetry.

Expanding the curvatures and integrating by parts gives
\begin{align}
S_{\mathrm{geom}}
=\frac1{16\pi\GN}\int_M\Bigg[
&\labterm{\frac12\varepsilon_{abcd}R^{ab}\wedge e^c\wedge e^d}{Einstein--Cartan}
+\labterm{\frac1{4\ell^2}\varepsilon_{abcd}e^a\wedge e^b\wedge e^c\wedge e^d}{cosmological term}\nonumber
+\labterm{2\bar\Psi_i\wedge J\gamma_aD\Psi^i\wedge e^a}{Rarita--Schwinger}\nonumber\\[4pt]
&+\labterm{\frac1\ell e^a\wedge e^b\wedge
(\bar\Psi_i\wedge J\gamma_{ab}\Psi^i)}{AdS gravitino mass}+\labterm{\frac18
(\bar\Psi_i\wedge\gamma^{ab}\Psi^i)\wedge
(\bar\Psi_j\wedge J\gamma_{ab}\Psi^j)}{quartic gravitino term}\nonumber\\[4pt]
&-\labterm{2\ell\,\bar\Psi_i\wedge J(F_B)^i{}_{j}\wedge\Psi^j}{internal-curvature coupling}+\labterm{\frac{\ell^2}{4}\varepsilon_{abcd}R^{ab}\wedge R^{cd}}{Euler term}
 -\labterm{2\ell\,\dd(\bar\Psi_i\wedge JD\Psi^i)}{boundary term}\Bigg].\label{eq:expanded}
\end{align}
With the stated curvature conventions, the gravitational sector has $\Lambda_{\mathrm{cos}}=-3/\ell^2$, and the gravitino sector contains the Rarita--Schwinger kinetic term and AdS mass coupling. The internal-curvature coupling generally survives for $\mathcal N>1$. The Euler density contributes no bulk equations; manifolds with boundary require a separate boundary prescription. The displayed exact form records only the integration by parts.

Writing $T^a:=\dd e^a+\omega^a{}_b\wedge e^b$ for the ordinary spacetime torsion, one has $\mathcal T^a=T^a-\tfrac12\bar\Psi_i\wedge\gamma^a\Psi^i$. The reduction is off shell: the possible term $\bar\Psi_i\wedge J\gamma_a\Psi^i\wedge T^a$ vanishes by a Majorana identity, leaving no unspecified torsion remainder. Appendix~\ref{app:reduction} gives the derivation.

\section{The \texorpdfstring{$\mathcal N=1,2,4$}{N=1,2,4} examples}

\subsection{\texorpdfstring{$\mathcal N=1$}{N=1}: the complete minimal theory}

For one Majorana gravitino the internal sector is absent and $(\bar\Psi\wedge\gamma^{ab}\Psi)\wedge(\bar\Psi\wedge J\gamma_{ab}\Psi)=0$ by the Fierz identity. Equation~\eqref{eq:expanded} is therefore the first-order action of minimal AdS supergravity, together with its displayed Euler and boundary terms \cite{MM,Castellani}. Varying the independent Lorentz connection gives
\begin{equation}
 \varepsilon_{abcd}\mathcal T^c\wedge e^d=0,
 \qquad\text{hence}\qquad \mathcal T^a=0
\end{equation}
for an invertible coframe. This fixes the metric-compatible connection uniquely:
\begin{equation}\label{eq:contorsion}
 \omega^{ab}=\omega_{\mathrm{LC}}^{ab}(e)+K^{ab},
 \qquad K^a{}_b\wedge e^b=\tfrac12\bar\Psi\wedge\gamma^a\Psi.
\end{equation}
The connection therefore has fermion-induced ordinary spacetime torsion and $\mathcal T^a=0$. Local supersymmetry uses this connection equation in the 1.5-order formalism, or a corresponding correction to $\delta\omega$ in the first-order formalism \cite{Castellani}. The fixed-insertion action is not invariant under unrestricted orthosymplectic gauge transformations.

\subsection{\texorpdfstring{$\mathcal N=2$}{N=2}: the graviphoton sector}

The pure gravity multiplet consists of $e^a$, two gravitini, and one graviphoton \cite{EderSahlmann}. Locally, setting $B=a\,\mathsf T$ with $\mathsf T\in\mathfrak{so}(2)$ a fixed generator yields $F_B=f\,\mathsf T$ and $f=\dd a$. The constant matrix insertion in \eqref{eq:SMM} does not generate the Maxwell kinetic term. A complete action has the organization
\begin{equation}\label{eq:N2}
 S_{\mathcal N=2}=S_{\mathrm{geom}}+S_{\mathrm{Maxwell}}+S_{\mathrm{comp}},
 \qquad S_{\mathrm{Maxwell}}=-\frac1{2g_a^2}\int_M f\wedge\star f.
\end{equation}
Here $\star$ is the Hodge operator of the coframe metric; the graviphoton normalization and gauging determine $g_a$. Local supersymmetry fixes $S_{\mathrm{comp}}$, including Pauli terms and any required adjustments to the couplings in $S_{\mathrm{geom}}$. A complete curvature formulation can use a sector-dependent operator incorporating the spacetime Hodge star in the internal sector \cite{EderSahlmann}.

\subsection{\texorpdfstring{$\mathcal N=4$}{N=4}: scalar and spin-one-half completion}

For pure $\mathcal N=4$ supergravity, the gravity multiplet contains four gravitini, six vectors, four spin-one-half fields $\lambda^i$, and two real scalars \cite{N4}. The latter parameterize
\begin{equation}
 \frac{\mathrm{SL}(2,\mathbb R)}{\mathrm{SO}(2)},
 \qquad \tau=\chi+i e^{-\phi},
 \qquad \frac{\dd\tau\,\dd\bar\tau}{(\operatorname{Im}\tau)^2}
       =\dd\phi^2+e^{2\phi}\dd\chi^2.
\end{equation}
A fully supersymmetric AdS vacuum requires an $\mathfrak{so}(3)\oplus\mathfrak{so}(3)\cong\mathfrak{so}(4)$ gauging, with both electric and magnetic components in the standard $\mathrm{SL}(2)$-covariant description \cite{LouisTriendl}. After choosing a local electric frame and including the gauge couplings, the six potentials can be organized into $B$. The gauging and symplectic frame are additional data \cite{N4}. The full action can be arranged schematically as
\begin{equation}\label{eq:N4}
 S_{\mathcal N=4}=S_{\mathrm{geom}}+S_{\mathrm{gauge}}
                   +S_{\mathrm{matter}}+S_{\mathrm{int}}.
\end{equation}
Here $S_{\mathrm{gauge}}$ supplies scalar-dependent vector kinetic and theta terms, $S_{\mathrm{matter}}$ supplies scalar and spin-one-half kinetic terms, and $S_{\mathrm{int}}$ supplies the remaining interactions, including the potential, fermion shifts, Pauli couplings, and corrections to couplings already present in $S_{\mathrm{geom}}$. The chosen AdS vacuum fixes $\ell$; the completion restores the scalar dependence of the potential and gravitino shifts. Equation~\eqref{eq:N4} organizes the full theory rather than deriving it from the matrix pairing. Spin-one-half currents can also modify \eqref{eq:contorsion}.

\section{Higher-dimensional outlook}

The four-dimensional construction uses the exceptional isomorphism $\mathfrak{so}(2,3)\cong\mathfrak{sp}(4,\mathbb R)$: the entire symplectic block is spanned by the Lorentz and translational generators. Spin representations and even/odd matrix blocks remain available in higher dimensions, but closure can require additional Clifford generators and fields. For example, the even algebra of $\mathfrak{osp}(1\vert32)$ is spanned by eleven-dimensional gamma matrices of ranks one, two, and five, with $528=11+55+462$. Its connection consequently includes a Lorentz-tensor one-form $b^{a_1\cdots a_5}$ in addition to the vielbein, spin connection, and gravitino \cite{TroncosoZanelli,IzaurietaRodriguez}.

Such a gauge connection defines a Cartan connection only if it satisfies absolute parallelism for the chosen isotropy. With Lorentz isotropy $\mathfrak h=\mathfrak{so}(1,10)$, the quotient of $\mathfrak{osp}(1\vert32)$ has superdimension $(473\vert32)$, so it cannot solder an $(11\vert32)$-dimensional superspace. Choosing the full even isotropy instead gives a purely odd semi-Cartan model, while a Lorentz-isotropy interpretation would require an enlarged base and suitable nondegeneracy conditions.

Conventional eleven-dimensional supergravity also contains a three-form potential \cite{CJS}. Free differential algebras incorporate this field directly, whereas hidden-superalgebra formulations express it through additional one-forms and fermionic generators \cite{HiddenFDA}. These provide possible routes beyond the present construction. Higher-dimensional matrix actions, including Chern--Simons actions with $\dd L_{11}\propto\Str(\cF^6)$, are known \cite{TroncosoZanelli}; relations to sectors of conventional eleven-dimensional supergravity have also been investigated \cite{IzaurietaRodriguez}. These results do not establish a general fixed-insertion curvature formulation of conventional higher-dimensional supergravity. An extension preserving the simplicity of the four-dimensional action remains a question for further investigation.

\appendix
\section{Spin representation and sign conventions}\label{app:spin}

Let $\widetilde\gamma_a$ be the mostly-minus Weyl matrices and define the matrices used in the text by
\begin{equation}
 \widetilde\gamma_a=\begin{pmatrix}0&\sigma_a\\\bar\sigma_a&0\end{pmatrix},
 \qquad\gamma_a=i\widetilde\gamma_a,
 \qquad\sigma_a=(\mathbb I_2,\vec\sigma),
 \qquad\bar\sigma_a=(\mathbb I_2,-\vec\sigma).
\end{equation}
Then $\{\gamma_a,\gamma_b\}=2\eta_{ab}$ with $\eta=\operatorname{diag}(-,+,+,+)$. The chirality, duality, and trace conventions are
\begin{align}
 \gamma_5&=-i\gamma_0\gamma_1\gamma_2\gamma_3
       =\operatorname{diag}(\mathbb I_2,-\mathbb I_2),
 &J&=i\gamma_5,\\
 P_\pm&=\tfrac12(\mathbb I_4\pm\gamma_5),
 &\gamma_{ab}J&=\tfrac12\varepsilon_{abcd}\gamma^{cd},\\
 \Tr(\gamma_{ab}\gamma_{cd}J)&=-4\varepsilon_{abcd},
 &\Tr(\gamma_a\gamma_bJ)&=\Tr(\gamma_{ab}\gamma_cJ)=0.
\end{align}
In particular, $\Tr(\gamma_{ab}\gamma_{cd}\gamma_5)=4i\varepsilon_{abcd}$. In this Weyl realization one may take $C=\gamma_2\gamma_0$ and the Majorana real structure $\Psi=\gamma_2\Psi^*$; these obey $C^T=-C$ and $\gamma_a^TC=-C\gamma_a$. The real Majorana subspace is isomorphic to $\mathbb R^4$ even though the displayed matrices are complex.

For the symplectic-first ordering, the evaluated even supertranspose can be taken as
\begin{equation}
 \begin{pmatrix}a&b\\c&d\end{pmatrix}^{sT}
 =\begin{pmatrix}a^T&-c^T\\b^T&d^T\end{pmatrix},
 \qquad\mathcal J=\operatorname{diag}(C,\mathbb I_{\mathcal N}).
\end{equation}
The condition $X^{sT}\mathcal J+\mathcal JX=0$ then gives $c=-b^TC$ and the two diagonal Lie algebras. The signed supertrace chosen in the text differs by an overall sign from the defining $\mathcal N\vert4$ convention; both yield invariant pairings.

On the ordinary spacetime $M$, homogeneous scalar Grassmann-valued forms of exterior degrees $p,q$ and coefficient parities $\epsilon_\alpha,\epsilon_\beta$ satisfy
\begin{equation}
 \alpha\wedge\beta=(-1)^{pq+\epsilon_\alpha\epsilon_\beta}\beta\wedge\alpha.
\end{equation}
Thus odd one-forms commute with each other, while odd two-forms anticommute. In matrix indices, Clifford completeness gives
\begin{equation}\label{eq:Fierz}
 \Psi^\alpha{}_{i}\wedge\bar\Psi^i{}_{\beta}
 =\frac14\left[\bar\Psi_{i\gamma}\wedge
       (\gamma_a)^\gamma{}_{\delta}\Psi^{\delta i}\right]
       (\gamma^a)^\alpha{}_{\beta}
 -\frac18\left[\bar\Psi_{i\gamma}\wedge
       (\gamma_{ab})^\gamma{}_{\delta}\Psi^{\delta i}\right]
       (\gamma^{ab})^\alpha{}_{\beta}.    
\end{equation}
The scalar coefficients on the right arise by contracting the left-hand side with the Clifford basis. The trace identities
\begin{equation}
 \Tr(\gamma_a\gamma_b)=4\eta_{ab},\qquad
 \Tr(\gamma_{ab}\gamma_{cd})=4(\eta_{ad}\eta_{bc}-\eta_{ac}\eta_{bd})
\end{equation}
also give the inverse projections \eqref{eq:projections}. Suppressing spinor indices in \eqref{eq:Fierz} recovers the familiar matrix identity
\begin{equation}
 \Psi\wedge\bar\Psi
 =\frac14(\bar\Psi_i\wedge\gamma_a\Psi^i)\gamma^a
  -\frac18(\bar\Psi_i\wedge\gamma_{ab}\Psi^i)\gamma^{ab}.
\end{equation}
Since $(CJ)^T=-CJ$ and $(CJ\gamma_a)^T=-CJ\gamma_a$, the relevant bilinear symmetries are
\begin{equation}\label{eq:bilinears}
 \bar\Psi_i\wedge J\Psi_j=-\bar\Psi_j\wedge J\Psi_i,
 \qquad \bar\Psi_i\wedge J\gamma_a\Psi^i=0.
\end{equation}
The first identity explains why contraction with the antisymmetric internal curvature need not vanish. For a single Majorana one-form, \eqref{eq:Fierz} also gives $(\bar\Psi\wedge\gamma^{ab}\Psi)\wedge(\bar\Psi\wedge J\gamma_{ab}\Psi)=0$.

\section{Reduction of the matrix action}\label{app:reduction}

For the off-diagonal product in \eqref{eq:indextrace}, exchanging the odd two-forms gives
\begin{equation}
 \rho^\alpha{}_{i}\wedge\bar\rho^i{}_{\beta}J^\beta{}_{\alpha}
 =-\bar\rho^i{}_{\beta}\wedge J^\beta{}_{\alpha}\rho^\alpha{}_{i}
 =-\bar\rho_i\wedge J\rho^i.
\end{equation}
For the diagonal product, the trace of the two Lorentz generators gives $-4\varepsilon_{abcd}$, while every term containing $\mathcal T^a$ vanishes. Hence
\begin{equation}
 \Str(\cF\wedge\mathbf P\cF\mathbf\Gamma)
 =-\frac14\varepsilon_{abcd}\mathcal R^{ab}\wedge\mathcal R^{cd}
   +\frac2\ell\bar\rho_i\wedge J\rho^i.
\end{equation}
Substituting the curvature coefficients in \eqref{eq:curvatures}, the first contribution to the Lagrangian becomes
\begin{align}
 \frac{\ell^2}{4}\varepsilon_{abcd}\mathcal R^{ab}\wedge\mathcal R^{cd}
 ={}&\frac{\ell^2}{4}\varepsilon_{abcd}
       \left(R^{ab}+\frac1{\ell^2}e^a\wedge e^b\right)
       \wedge\left(R^{cd}+\frac1{\ell^2}e^c\wedge e^d\right)\nonumber\\
 &+\frac\ell2\left(R^{ab}+\frac1{\ell^2}e^a\wedge e^b\right)
       \wedge(\bar\Psi_i\wedge J\gamma_{ab}\Psi^i)+\frac18(\bar\Psi_i\wedge\gamma^{ab}\Psi^i)
       \wedge(\bar\Psi_j\wedge J\gamma_{ab}\Psi^j).
\end{align}
For the fermionic contribution, \eqref{eq:spinorderivative} gives
\begin{align}
 (D^2\Psi^i)^\alpha
 &=\frac14R^{ab}\wedge(\gamma_{ab})^\alpha{}_{\beta}\Psi^{\beta i}
   +(F_B)^i{}_{j}\wedge\Psi^{\alpha j},\\
 \dd(\bar\Psi_i\wedge JD\Psi^i)
 &=D\bar\Psi_i\wedge JD\Psi^i-\bar\Psi_i\wedge JD^2\Psi^i.
\end{align}
Expanding $\rho^i=D\Psi^i+\ell^{-1}e\wedge\Psi^i$ and using the diagonal axial-vector identity in \eqref{eq:bilinears} yields
\begin{align}
 -2\ell\,\bar\rho_i\wedge J\rho^i
 ={}&-\frac\ell2R^{ab}\wedge(\bar\Psi_i\wedge J\gamma_{ab}\Psi^i)
      +2\bar\Psi_i\wedge J\gamma_aD\Psi^i\wedge e^a\nonumber\\
 &+\frac1{2\ell}e^a\wedge e^b\wedge(\bar\Psi_i\wedge J\gamma_{ab}\Psi^i)
      -2\ell\,\bar\Psi_i\wedge J(F_B)^i{}_{j}\wedge\Psi^j-2\ell\,\dd(\bar\Psi_i\wedge JD\Psi^i).
\end{align}
The $R\Psi\Psi$ terms cancel and the mass terms add, yielding \eqref{eq:expanded} off shell. Internal contractions originate in the block product, and Lorentz contractions in the Clifford expansion.

\section*{Acknowledgments}
I would like to thank Maxim Zabzine for several helpful discussions during my visit to Uppsala, as well as Jan Slov\'ak for his valuable input throughout this work and for reviewing the manuscript. The author was supported by the Czech Science Foundation (GA\v{C}R) under the research project ``Cartan supergeometries and Higher Cartan geometries'' (Grant No.~GA24-10887S) and by the European Union's Horizon Europe research and innovation programme under the Marie Sk\l{}odowska-Curie grant agreement No.~101086123 (CaLIGOLA). This research was supported by the Simons Foundation grant SFI-MPS-T-Institutes-00010825, and by State Treasury funds as part of a task commissioned by the Minister of Science and Higher Education under the project ``Organization of the Simons Semesters at the Banach Center --- New Energies in 2026--2028'' (MNiSW/2025/DAP/491).

\end{document}